\documentclass[journal]{IEEEtran}
\usepackage{amsmath,amssymb,amsthm}
\usepackage{graphicx}
\usepackage{booktabs}
\usepackage{algorithm}
\usepackage{algpseudocode}
\usepackage{url}

\newtheorem{proposition}{Proposition}

\DeclareMathOperator{\Ex}{\mathbb{E}}
\newcommand{\ebno}{E_b/N_0}
\newcommand{\cA}{\mathcal{A}}

\begin{document}

\title{Gaussian-Approximation Versus 5G Polar Codes Under CRC-Aided List Decoding}

\author{Giorgio~Taricco%
\thanks{G. Taricco is with the Department of Electronics and
Telecommunications (DET), Politecnico di Torino, Torino, Italy
(e-mail: taricco@polito.it).}}

\maketitle

\begin{abstract}
We compare SNR-matched Gaussian approximation (GA) with the 5G NR polar
reliability sequence over binary-input AWGN without rate matching.
At length $512$ and inner dimension $256$, GA yields lower block error rates under
successive cancellation and list decoding without a CRC. With list size $8$,
the ranking reverses with CRC-11 and CRC-24C at $\ebno=2.25$~dB. Exact spectra
and error classification show that weight-$8$ codewords account for most
excess 5G errors without a CRC. The tested CRCs eliminate these codewords,
and nearly all errors with CRC-11 and CRC-24C occur when the transmitted
path is pruned from the list.
\end{abstract}

\begin{IEEEkeywords}
Polar codes, code construction, Gaussian approximation, 5G NR, successive-cancellation list decoding, CRC, weight spectrum.
\end{IEEEkeywords}

\section{Introduction}

\IEEEPARstart{A}{polar} code of length $N=2^n$ is specified by its information set
$\cA\subseteq\{0,\dots,N-1\}$. The remaining input positions are
frozen~\cite{arikan2009}. For successive-cancellation (SC) decoding,
synthetic bit-channel reliabilities can be evaluated by density
evolution~\cite{mori2009}, bounded through channel
approximations~\cite{tal2013}, or estimated by the Gaussian
approximation (GA) at a design signal-to-noise ratio
(SNR)~\cite{chung2001,trifonov2012}. The 5G NR standard uses a fixed
nested reliability sequence for $N\le1024$~\cite{ts38212,bioglio2021}.
We ask how the relative performance of the two constructions changes
between SC and successive-cancellation list (SCL) decoding, and how an
outer cyclic redundancy check (CRC) affects that comparison.

We make three contributions.
\begin{itemize}
\item We compare the two constructions under SC, SCL, and CRC-aided SCL
using paired trials with identical payloads and noise. We separate path
loss from path selection and certify errors when the decoder finds a
more likely admissible codeword. These diagnostics help interpret the
performance rankings (Sections~\ref{sec:results} and~\ref{sec:discussion}).
\item We derive an exact integral representation of the GA function and
an asymptotic expansion with a remainder bound. These results yield a
log-domain recursion with an asymptotic check-node update for large
means (Section~\ref{sec:ga}).
\item We give an exact recursive enumerator for codewords up to a weight
threshold and use it to obtain low-weight spectra for CRC-concatenated
polar codes at $N=512$ (Section~\ref{sec:enum}).
\end{itemize}

\section{System Model}\label{sec:model}

We encode $\mathbf{x}=\mathbf{u}\mathbf{G}_N$ over $\mathbb{F}_2$,
where $\mathbf{G}_N=\mathbf{F}^{\otimes n}$ and
$\mathbf{F}=\begin{bmatrix}1&0\\1&1\end{bmatrix}$. We use natural
indexing and set $u_i=0$ for $i\notin\cA$. Since the bit-reversal
permutation commutes with $\mathbf{G}_N$, including it in the generator
only permutes the channel uses. The 5G construction takes the $K+r$
most reliable indices below $N$ from the NR sequence~\cite{ts38212}.
The $K$ payload bits followed by the $r$ CRC bits occupy $\cA$ in
increasing index order. We use the TS~38.212 generator polynomials
for CRC-6, CRC-11 and CRC-24C, with $r=0$ for the comparison without
a CRC. We omit rate matching, CRC interleaving and 5G parity-check bits.

The BPSK-AWGN channel is $y_k=1-2x_k+z_k$, where the $z_k$ are
independent with $z_k\sim\mathcal{N}(0,\sigma^2)$ and
$\sigma^2=(2E_s/N_0)^{-1}$. With $E_b$ denoting energy per payload bit,
$E_s/N_0=R\,\ebno$ with $R=K/N$. The channel log-likelihood ratio
(LLR) is $L_k=2y_k/\sigma^2$.

We use SCL with list size $L$ ($L=1$ for SC)~\cite{tal2015}, with
exact LLR updates and path metrics~\cite{balatsoukas2015}. The decoder
selects the most likely surviving path that passes the CRC. When no
candidate passes or no CRC is used, it selects the most likely path
in the list~\cite{niu2012}. A block error is an error in any payload bit.

\section{Gaussian-Approximation Construction}\label{sec:ga}

Under the GA, the LLR of bit-channel $i$ is modeled as $\mathcal{N}(m_i,2m_i)$~\cite{chung2001,trifonov2012}. Starting from $m=4E_s/N_0$, each of the $n$ polarization steps maps a mean $m$ into
\begin{equation}\label{eq:ga}
m^- = \phi^{-1}\!\big(1-(1-\phi(m))^2\big),\qquad m^+=2m,
\end{equation}
where
\begin{equation}
\phi(x)=1-\frac{1}{\sqrt{4\pi x}}\int_{-\infty}^{\infty}\tanh\frac{l}{2}\,e^{-(l-x)^2/(4x)}\,dl .
\end{equation}
The most significant bit of $i$ selects the first, channel-side step ($0$ for $m^-$, $1$ for $m^+$), and $P_e(W_N^{(i)})\approx Q(\sqrt{m_i/2})$. The information set consists of the $K+r$ indices with the largest $m_i$.

A direct implementation of~\eqref{eq:ga} fails for large $N$ or SNR, because $\phi(m)$ underflows for large $m$ and $1-\phi(m)$ cancels for small $m$. We work with $\ln\phi$ throughout. For small $x$, we use $1-\phi(x)=\Ex[\tanh(L/2)]$ with $L\sim\mathcal{N}(x,2x)$, which avoids cancellation. For large $x$, we use the following representation.

\begin{proposition}\label{prop:phi}
For $x>0$,
\begin{equation}\label{eq:phirep}
\phi(x)=\frac{2e^{-x/4}}{\sqrt{\pi x}}\int_{0}^{\infty}\frac{e^{-u^2/x}}{\cosh u}\,du,
\end{equation}
and
\begin{equation}\label{eq:phiasym}
\phi(x)=\sqrt{\frac{\pi}{x}}\,e^{-x/4}\left(1-\frac{\pi^2}{4x}+\varepsilon(x)\right),\quad 0\le\varepsilon(x)\le\frac{5\pi^4}{32x^2}.
\end{equation}
\end{proposition}
\begin{IEEEproof}
In the definition of $\phi(x)$, write $1-\tanh(l/2)=e^{-l/2}/\cosh(l/2)$.
The factor $e^{-l/2}$ cancels the linear term in the Gaussian exponent, giving
\[
\phi(x)=\frac{e^{-x/4}}{\sqrt{4\pi x}}
\int_{-\infty}^{\infty}\frac{e^{-l^2/(4x)}}{\cosh(l/2)}\,dl.
\]
The integrand is even. Doubling the integral over $l\ge 0$ and setting
$l=2u$ gives~\eqref{eq:phirep}.

For $v\ge0$, Taylor's theorem gives $0\le e^{-v}-1+v\le v^2/2$.
Applying this bound with $v=u^2/x$ in~\eqref{eq:phirep} and writing
$J_k=\int_0^\infty u^{2k}/\cosh u\,du$ gives
\[
\sqrt{\frac{x}{\pi}}e^{x/4}\phi(x)
=\frac{2}{\pi}\left(J_0-\frac{J_1}{x}\right)+\varepsilon(x),
\]
where $0\le\varepsilon(x)\le J_2/(\pi x^2)$.
For $u>0$, the geometric series
$1/\cosh u=2\sum_{j\ge0}(-1)^j e^{-(2j+1)u}$
has partial sums bounded in magnitude by $2e^{-u}$.
Term-by-term integration by dominated convergence gives
$J_k=2(2k)!\,\beta(2k+1)$, where $\beta$ is the Dirichlet beta function.
Substituting $J_0=\pi/2$, $J_1=\pi^3/8$ and $J_2=5\pi^5/32$
yields~\eqref{eq:phiasym}.
\end{IEEEproof}

For large $m$, the expansion~\eqref{eq:phiasym} gives an explicit approximation to the check-node update in~\eqref{eq:ga}, avoiding the evaluation and inversion of the exponentially small $\phi$.

\begin{proposition}\label{prop:update}
As $m\to\infty$, the check-node update in~\eqref{eq:ga} satisfies
\begin{equation}\label{eq:mminus}
m^-=m-4\ln2+\frac{8\ln2}{m}-\frac{\delta_2}{m^2}+O(m^{-3}),
\end{equation}
with $\delta_2=16\ln2-16\ln^22+4\pi^2\ln2\approx30.77$.
\end{proposition}
\begin{IEEEproof}
Put $\delta=m-m^-$ and $a=4\ln2$. The recursion~\eqref{eq:ga} gives
\[
\ln\frac{\phi(m^-)}{\phi(m)}
=\ln(2-\phi(m))=\frac{a}{4}+O(\phi(m)).
\]
The integral in~\eqref{eq:phirep} is $J_0+O(x^{-1})$. Differentiating
under the integral sign gives its derivative as $x^{-2}(J_1+O(x^{-1}))$.
Both estimates follow from $0\le 1-e^{-u^2/x}\le u^2/x$.
Using $J_1/J_0=\pi^2/4$, we obtain
\[
-(\ln\phi)'(x)=\frac14+\frac{1}{2x}-\frac{\pi^2}{4x^2}+O(x^{-3}).
\]
The function $\phi$ extends continuously to $\phi(0)=1$ and has a positive
minimum on every bounded closed interval in $[0,\infty)$. Thus,
$\phi(m^-)\to0$ implies $m^-\to\infty$. The mean value theorem
then gives $\delta=O(1)$. Integrating the expansion from $m-\delta$ to
$m$ and using the exponential decay of $\phi(m)$ gives
\[
a=\delta+\frac{2\delta}{m}+\frac{\delta^2-\pi^2\delta}{m^2}
  +O(m^{-3}).
\]
This first gives $\delta=a+O(m^{-1})$. Replacing $\delta$ by $a$ in
the $m^{-2}$ term and dividing by $1+2/m$ yields
$\delta=a-2a/m+(4a-a^2+\pi^2a)/m^2+O(m^{-3})$, which is~\eqref{eq:mminus}.
\end{IEEEproof}

We propagate $\ln m$ to represent small means without underflow. The check-node update uses $m^-\simeq m^2/2$ for $m<10^{-8}$ and the truncated expansion~\eqref{eq:mminus} for $m>300$. In the intermediate range, we evaluate~\eqref{eq:ga} by log-domain arithmetic and interpolation in a table of $\ln\phi$. The construction costs $O(N\log N)$ operations.

\emph{Validation.} Against adaptive quadrature, the relative error in $\ln\phi$ was at most $1.9\times10^{-7}$ over $10^{-9}\le x\le10^3$. The absolute error of the truncated update was below $1.1\times10^{-5}$ for the tested $m\ge300$. The tested information sets satisfied the addition rule of the universal partial order~\cite{schuerch2016,bardet2016} over $256\le N\le2^{16}$ and $\ebno$ from $-3$ to $8$~dB. At $N=256$, $K=128$ and $\ebno=2$~dB, the GA ranking and a genie-aided SC ranking estimated from $10^5$ frames produced information sets differing by one index. On an independent set of $10^5$ frames, their SC block error rates (BLERs) were $0.1264$ and $0.1283$, respectively.

\section{Exact Enumeration of Low-Weight Codewords}\label{sec:enum}

The low-weight spectrum $\{A_d\}$ governs maximum-likelihood (ML) performance through the union bound $P_{\mathrm{ML}}\le\sum_{d\ge1}A_d\,Q(\sqrt{2dR\,\ebno})$. The complete weight distribution of polar codes can be computed exactly by the algorithm of Yao, Fazeli and Vardy~\cite{yao2024}, which also applies to codes with dynamically frozen bits and to CRC-precoded polar codes; its complexity, reduced by the lower-triangular affine automorphism group, allows lengths up to $128$. Closed forms are known for the number of minimum-weight codewords~\cite{bardet2016} and of codewords of weight $1.5\,d_{\min}$~\cite{dragoi2024}. Here, we need only the codewords of weight at most a threshold $D$, but at $N=512$. We obtain them with a simple top-down recursion that propagates a weighted coset problem and prunes by the remaining weight budget. A naive bottom-up use of the Plotkin structure fails, because the high-rate component codes at short lengths contain an enormous number of words below the threshold.

For $\mathbf{w}\in\mathbb{Z}_{\ge0}^N$ and $\boldsymbol{\tau}\in\mathbb{F}_2^N$ define the cost $c_{\mathbf{w},\boldsymbol{\tau}}(\mathbf{x})=\sum_k w_k\,(x_k\oplus\tau_k)$, so that $c_{\mathbf{1},\mathbf{0}}(\mathbf{x})$ is the Hamming weight. Let $\mathcal{C}(\cA)$ denote the polar code with information set $\cA$, $h=N/2$, $\cA_{\mathrm{lo}}=\{i\in\cA:i<h\}$, $\cA_{\mathrm{hi}}=\{i-h:i\in\cA,\,i\ge h\}$, and split $\mathbf{w}=(\mathbf{w}_1|\mathbf{w}_2)$, $\boldsymbol{\tau}=(\boldsymbol{\tau}_1|\boldsymbol{\tau}_2)$.

\begin{proposition}\label{prop:rec}
Every $\mathbf{x}\in\mathcal{C}(\cA)$ can be written uniquely as $\mathbf{x}=(\mathbf{a}\oplus\mathbf{b}\,|\,\mathbf{b})$ with $\mathbf{a}\in\mathcal{C}(\cA_{\mathrm{lo}})$, $\mathbf{b}\in\mathcal{C}(\cA_{\mathrm{hi}})$, and
\begin{equation}\label{eq:split}
c_{\mathbf{w},\boldsymbol{\tau}}(\mathbf{x})=c_{\mathbf{m},\,\boldsymbol{\tau}_1\oplus\boldsymbol{\tau}_2}(\mathbf{a})+c_{\mathbf{w}'(\mathbf{a}),\,\boldsymbol{\tau}'(\mathbf{a})}(\mathbf{b}),
\end{equation}
where $m_k=\min(w_{1,k},w_{2,k})$,
$d_k=a_k\oplus\tau_{1,k}\oplus\tau_{2,k}$, and
$w'_k=w_{1,k}+w_{2,k}-2m_kd_k$.
The target $\tau'_k$ is $a_k\oplus\tau_{1,k}$ if $w_{1,k}>w_{2,k}$
and $\tau_{2,k}$ otherwise.
\end{proposition}
\begin{IEEEproof}
The block form of $\mathbf{G}_N=\mathbf{F}\otimes\mathbf{G}_h$ gives the
stated decomposition with $\mathbf{a}=\mathbf{u}_{\mathrm{lo}}\mathbf{G}_h$
and $\mathbf{b}=\mathbf{u}_{\mathrm{hi}}\mathbf{G}_h$ for the two halves of
$\mathbf{u}$. The right half of $\mathbf{x}$ determines $\mathbf{b}$, and
the XOR of the two halves determines $\mathbf{a}$.

For fixed $a_k$, the two coordinates prefer $b_k=a_k\oplus\tau_{1,k}$
and $b_k=\tau_{2,k}$, respectively. Their preferred values differ
exactly when $d_k=1$. Choosing $b_k=\tau'_k$ satisfies a target of
maximal weight and incurs cost $m_kd_k$. Flipping $b_k$ complements
both mismatch indicators, so the cost becomes $w_{1,k}+w_{2,k}-m_kd_k$.
The pair therefore contributes $m_kd_k+w'_k(b_k\oplus\tau'_k)$.
Summing over $k$ gives~\eqref{eq:split}.
\end{IEEEproof}

Since both costs in~\eqref{eq:split} are nonnegative,
Algorithm~\ref{alg:enum} keeps only $\mathbf{a}$ with cost $c_a\le D$
and searches for the corresponding $\mathbf{b}$ with budget $D-c_a$.
The unique decomposition ensures that each feasible codeword is
returned once.

\begin{algorithm}[b]
\caption{$\textsc{Enum}(\cA,N,\mathbf{w},\boldsymbol{\tau},D)$}\label{alg:enum}
\begin{algorithmic}[1]
\If{$D<0$} \Return $\emptyset$ \EndIf
\If{$\cA=\emptyset$} \Return $\{(\mathbf{0},c_{\mathbf{w},\boldsymbol\tau}(\mathbf{0}))\}$ if $c_{\mathbf{w},\boldsymbol\tau}(\mathbf{0})\le D$, else $\emptyset$ \EndIf
\If{$N=1$} \Return $\{(y,w_0(y\oplus\tau_0)): y\in\{0,1\},\,w_0(y\oplus\tau_0)\le D\}$ \EndIf
\State $S\gets\emptyset$
\For{$(\mathbf{a},c_a)\in\textsc{Enum}(\cA_{\mathrm{lo}},\tfrac N2,\mathbf{m},\boldsymbol\tau_1\oplus\boldsymbol\tau_2,D)$}
  \State compute $\mathbf{w}'(\mathbf{a})$, $\boldsymbol\tau'(\mathbf{a})$ as in Proposition~\ref{prop:rec}
  \For{$(\mathbf{b},c_b)\in\textsc{Enum}(\cA_{\mathrm{hi}},\tfrac N2,\mathbf{w}',\boldsymbol\tau',D-c_a)$}
    \State $S\gets S\cup\{((\mathbf{a}\oplus\mathbf{b}|\mathbf{b}),\,c_a+c_b)\}$
  \EndFor
\EndFor
\State \Return $S$
\end{algorithmic}
\end{algorithm}

\emph{CRC-concatenated codes.} Since $\mathbf{G}_N^2=\mathbf{I}$ over $\mathbb{F}_2$, each enumerated codeword yields its input $\mathbf{u}=\mathbf{x}\mathbf{G}_N$; the codeword belongs to the concatenated code if and only if the bits $\mathbf{u}_\cA$, read as payload followed by CRC, satisfy the CRC. Filtering the enumerated list in this way gives the exact low-weight spectrum of the concatenated code. For larger weights, a C implementation of the same recursion visits the codewords without storing them and checks the CRC of each one as it is found.

\emph{Validation.} The enumerator reproduces the exhaustively computed weight distributions up to $D\in\{N/4,N/2\}$ for $N\in\{16,32,64\}$ and several GA and 5G information sets, and the known spectrum $A_8=620$, $A_{12}=13888$, $A_{16}=36518$ of the Reed--Muller code $\mathrm{RM}(2,5)$. For $N=512$ and $K+r=256$, the Python and C implementations give the same spectra at $D=16$. For the 5G $(128,64)$ polar code without CRC, the C implementation matches the counts in Table~VIII of~\cite{yao2024} for all weights up to $24$.

\section{Numerical Results}\label{sec:results}

\begin{table}[t]
\centering
\caption{Exact numbers $A_d$ of codewords of weight $d$, $N=512$, $K+r=256$, bare polar code and CRC-11-concatenated code ($K=245$), for the information sets simulated with CRC-11 (GA designed at the stated $\ebno$; the sets for $1$ to $1.75$~dB coincide). No other positive weights occur up to $28$.}
\label{tab:spec}
\setlength{\tabcolsep}{4pt}
\begin{tabular}{lrrrrr}
\toprule
Information set & $A_8$ & $A_{16}$ & $A_{20}$ & $A_{24}$ & $A_{28}$\\
\midrule
\multicolumn{6}{l}{\emph{bare polar code}}\\
5G NR & 64 & 105{,}696 & 16{,}384 & 39{,}263{,}936 & 292{,}077{,}568\\
GA, 1--1.75~dB & 64 & 117{,}984 & 16{,}384 & 46{,}063{,}296 & 420{,}265{,}984\\
GA, 2.0~dB & 0 & 69{,}216 & 0 & 26{,}684{,}928 & 299{,}663{,}360\\
GA, 2.25~dB & 0 & 61{,}024 & 0 & 22{,}982{,}144 & 210{,}534{,}400\\
\midrule
\multicolumn{6}{l}{\emph{with CRC-11}}\\
5G NR & 0 & 58 & 24 & 18{,}660 & 142{,}228\\
GA, 1--1.75~dB & 0 & 54 & 8 & 21{,}769 & 205{,}155\\
GA, 2.0~dB & 0 & 26 & 0 & 13{,}314 & 147{,}016\\
GA, 2.25~dB & 0 & 26 & 0 & 11{,}199 & 102{,}786\\
\bottomrule
\end{tabular}
\end{table}

\begin{table*}[t]
\centering
\caption{Effect of the CRC, $N=512$, $K+r=256$, SCL with $L=8$, $\ebno=2.25$~dB. $d$ is the minimum distance and $A_d$ is the number of codewords at that distance. Error columns: frame errors, of which path-selection (PS) and ML-certified (MLC) errors; discordant frames: decoded in error by one set only.}
\label{tab:crc}
\setlength{\tabcolsep}{3.5pt}
\begin{tabular}{lrrccccc}
\toprule
 & \multicolumn{2}{c}{$d$: $A_d$} & \multicolumn{2}{c}{BLER$\times10^{3}$ (95\% CI)} & \multicolumn{2}{c}{errors / PS / MLC} & discordant frames\\
CRC ($K$) & 5G & GA & 5G & GA & 5G & GA & GA-only / 5G-only ($p$)\\
\midrule
none (256) & 8: 64 & 16: 58{,}976 & 16.9 (15.7--18.1) & 7.03 (6.28--7.87) & 725 / 698 / 718 & 302 / 279 / 297 & 277 / 700 ($7\times10^{-43}$)\\
CRC-6 (250) & 16: 1{,}851 & 16: 1{,}702 & 1.34 (1.20--1.50) & 1.53 (1.38--1.71) & 300 / 56 / 66 & 343 / 62 / 77 & 339 / 296 ($0.095$)\\
CRC-11 (245) & 16: 58 & 16: 26 & 1.64 (1.47--1.84) & 2.02 (1.82--2.23) & 303 / 0 / 0 & 372 / 0 / 1 & 368 / 299 ($0.008$)\\
CRC-24C (232) & 24: 2 & 28: 12 & 5.76 (5.15--6.43) & 8.08 (7.36--8.88) & 309 / 0 / 0 & 434 / 0 / 0 & 418 / 293 ($3\times10^{-6}$)\\
\bottomrule
\multicolumn{8}{l}{\footnotesize Intervals and McNemar $p$-values are nominal.}
\end{tabular}
\end{table*}

All simulations use $N=512$ and pair the GA and 5G constructions on the
same payloads and noise realizations. We design each GA set at the
operating $\ebno$ and payload rate $K/N$. The two information sets are
related by two to four index swaps in the configurations considered here.
Runs stop once both sets reach at least $100$ frame errors for SC and
$300$ for SCL. The simulator uses NumPy's PCG64 generator with seed $1$.
We report marginal $95\%$ Wilson intervals and pointwise $p$-values
from the exact conditional McNemar calculation on discordant pairs.
Both are nominal because the stopping rule depends on the observed
error counts. In a check with $L=256$ and
$(N,K)=(16,8)$, SCL retained all paths and agreed with brute-force ML
on all $3000$ test frames.

\subsection{SC decoding}
\begin{figure}[t]
\centering
\includegraphics[width=\columnwidth]{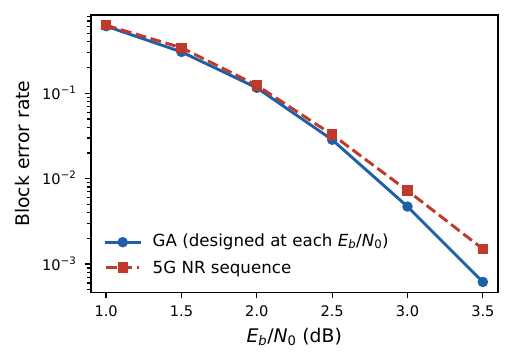}
\caption{SC decoding, $N=512$, $K=256$: GA information set designed at each $\ebno$ versus the 5G NR sequence. Same payloads and noise for both sets; each point has at least $100$ frame errors for each set.}
\label{fig:sc}
\end{figure}

The GA set has a lower BLER throughout the SNR range in
Fig.~\ref{fig:sc}. Its advantage grows with SNR and reaches a factor
of $2.4$ at $\ebno=3.5$~dB.

\subsection{SCL decoding}
\begin{figure}[t]
\centering
\includegraphics[width=\columnwidth]{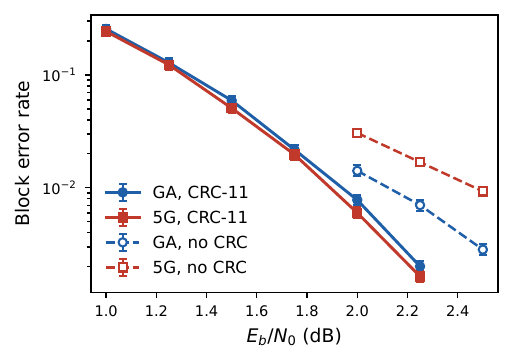}
\caption{SCL decoding with $L=8$, $N=512$. Solid: with CRC-11, $K=245$. Dashed: without CRC, $K=256$. GA designed at each $\ebno$ and at the actual rate. Each point has at least $300$ frame errors for each set; bars are nominal $95\%$ Wilson intervals.}
\label{fig:scl}
\end{figure}

Fig.~\ref{fig:scl} shows that with CRC-11 the 5G set has the lower
observed BLER at all six SNRs. The nominal paired $p$-values are below
$0.05$ at $\ebno=1.5$, $2$ and $2.25$~dB. Without a CRC, GA has the
lower BLER at all three tested SNRs (nominal $p<10^{-31}$ at each
point), and the 5G-to-GA BLER ratio rises
from $2.16$ to $3.28$.

\subsection{Error classification}
An error is classified as path loss if the transmitted path is absent
from the final list, and as path selection if it survives but the
decoder outputs another path~\cite{piao2023}. An error is ML-certified
if the selected codeword has strictly higher likelihood than the
transmitted word and belongs to the code being decoded, including any
CRC constraint. An ML decoder would also err on every such frame.

With CRC-11, only $4$ of the $4486$ errors across the six SNRs were
path-selection errors, and $16$ were ML-certified. With CRC-24C, all
errors at $2.25$~dB were path losses. Without a CRC,
more than $90\%$ of errors in both sets were ML-certified at every
tested SNR.

\subsection{Low-weight spectra}
Row $448$ of $\mathbf{G}_{512}$ is the only weight-$8$ generator row
in the 5G set and gives rise to its $64$ weight-$8$ codewords
(Table~\ref{tab:spec}). The GA sets also include that row at the lower
design SNRs and exclude it from $2$~dB onward. CRC-11 removes all
weight-$8$ codewords. At $2.25$~dB the concatenated GA code has fewer
codewords at every positive weight up to $28$ present in the 5G code, even though
its BLER is higher.

In the no-CRC simulations, the Hamming distances of the decoded words
show that errors at distance $8$ account for $68$ to $81\%$ of the
excess 5G errors. Distance $16$ accounts for most of the remainder.

With CRC-11, the weight-$16$ union-bound terms are more than two orders
of magnitude below the observed SCL BLERs at $2$ and $2.25$~dB.
For the GA set at $2.25$~dB, the random-CRC estimate $2^{-r}A_{16}$ gives
$61{,}024/2^{11}\approx30$ against the enumerated $26$ with CRC-11, but
$61{,}024/2^{6}\approx954$ against $1{,}702$ with CRC-6.

\subsection{CRC length}
At $\ebno=2.25$~dB with $K+r=256$, all tested CRCs remove the weight-$8$
codewords. Table~\ref{tab:crc} shows a lower observed BLER for 5G with
CRC-11 and CRC-24C (nominal paired $p<0.05$). With CRC-6 the difference is
inconclusive, and path selection accounts for a substantial share of
errors. CRC-6 gives the lowest absolute BLER for both sets at this
operating point. At fixed $K+r$, increasing the CRC length lowers the
payload rate and hence $E_s/N_0$ at the same payload-bit $\ebno$.

\section{Discussion}\label{sec:discussion}

The information-set criterion depends on the decoder. For SC, selecting
the most reliable synthetic bit-channels minimizes the sum of their
estimated error probabilities, the GA approximation to the union
bound. Without a CRC, most SCL errors are also ML errors, which makes the
low-weight spectrum relevant to the comparison. The distance-$8$
events link most of the excess 5G errors to row $448$ of $\mathbf{G}_{512}$.

In CRC-aided SCL, the CRC constrains the admissible final candidates,
and list pruning determines whether the transmitted path is available
for selection. When path loss dominates, bit-channel reliabilities
and the measured low-weight spectra give only a partial account of BLER.
This makes path survival a natural design criterion for CRC-aided SCL,
consistent with existing work on path-loss analysis and
construction~\cite{piao2023,noghrei2026,wang2026}. Controlled swaps
between frozen and information positions across several list sizes
could test how their placement in the decoding order affects survival.

The performance comparison covers $N=512$, payload rates near $1/2$
and list size $8$ in the simplified BPSK-AWGN chain of
Section~\ref{sec:model}. The CRC comparison uses BLER as its outcome.
Extending the results to the full
5G chain would require accounting for rate matching, CRC interleaving
and parity-check bits, and measuring undetected errors.

\section{Conclusion}

The observed rank reversal motivates evaluating polar frozen sets with the intended decoder, list size, and CRC.
For CRC-aided SCL, transmitted-path survival and the low-weight spectrum of the concatenated code provide complementary criteria for that evaluation.

\IEEEtriggeratref{10}

\end{document}